\documentclass{nature}
\usepackage[british]{babel}
\usepackage{graphicx}
\usepackage{amsmath,amssymb}
\usepackage[font={small,sf,stretch=1},labelfont=bf,labelsep=space]{caption}
\DeclareCaptionType{extendeddatafigure}[Extended Data Fig.][List of Extended Data Figures]
\usepackage[hidelinks]{hyperref}
\usepackage[switch]{lineno}
\usepackage{xcolor}

\def\AffUT{Department of Applied Physics, Graduate School of Engineering, The University of Tokyo, Bunkyo-ku, Tokyo 113-8656, Japan}
\def\AffRikenRAP{Spacetime Engineering Research Team, RIKEN Center for Advanced Photonics, Wako, Saitama 351-0198, Japan}

\hypersetup{
  pdftitle={A zero-dead-time optical lattice clock with continuously renewed atoms},
  pdfauthor={Ryoto Takeuchi, Koki Nishida, Shigenori Tsuji, Shoichi Okaba, Ichiro Ushijima, Masao Takamoto, Hidetoshi Katori}
}

\graphicspath{{figures/}}
\spacing{1}
\let\NatureInlineIncludeGraphics\includegraphics

\makeatletter
\renewenvironment{figure}{\@float{figure}}{\end@float}

\AtBeginDocument{\let\includegraphics\NatureInlineIncludeGraphics}
\makeatother

\title{A zero-dead-time optical lattice clock with\\continuously renewed atoms}

\author{Ryoto Takeuchi$^{1,2,\dagger}$, Koki Nishida$^{1,2,\dagger}$, Shigenori Tsuji$^{2,3}$, Shoichi Okaba$^{1,2}$, Ichiro Ushijima$^{1,2}$,\\ Masao Takamoto$^{2}$, and Hidetoshi Katori$^{1,2,*}$}

\begin{document}

\maketitle

\begin{affiliations}
\item \AffUT
\item \AffRikenRAP
\item JEOL Ltd., Akishima, Tokyo 196-8558, Japan
\end{affiliations}
\noindent$^\dagger$These authors contributed equally to this work.\par
\noindent$^*$e-mail: \texttt{katori@amo.t.u-tokyo.ac.jp}\par

\begin{abstract}
Optical clocks use atomic transitions to control laser frequency and resolve fractional frequency shifts at the \(10^{-18}\) level, enabling precision tests and gravitational sensing\cite{Tak20,McGrew18,Bothwell22,Sanner19}. Their performance relies on an ultrastable laser\cite{Kessler12,Matei17,Haf15} preserving phase between atomic measurements. In conventional optical lattice clocks, atoms are prepared, interrogated and detected serially in time; the gaps alias laser noise through the Dick effect\cite{Santarelli98}. Existing zero-dead-time clocks fill these gaps by alternating between independently prepared ensembles\cite{Sch16,Liu25}. Longitudinal interrogation of transported atoms offers a single-stream alternative\cite{Kat21,Nis26}, but its ability to stabilise a clock laser has not been demonstrated. Here we show that a moving optical lattice maps the clock sequence from time into space, providing uninterrupted feedback from a continuously renewed stream of \(^{88}\mathrm{Sr}\) atoms. The stabilised light resolves Ramsey fringes with a 12-s dark time on an independent \(^{87}\mathrm{Sr}\) clock transition and reaches a fractional comparison instability of \(5\times10^{-18}\) after a few hundred seconds. At higher transport speed, feedback suppresses added laser noise with a \(1\times10^{-15}\) flicker floor. These modes demonstrate the complementary functions of a two-zone clock\cite{Kat21}: narrow-linewidth frequency discrimination and rapid stabilisation. Together, these results provide an experimental blueprint for compact optical clocks targeting \(10^{-18}\)-level stability using centimetre-scale reference cavities\cite{Davila17}.
\end{abstract}

\section*{Introduction}

An optical clock combines two complementary systems: an atomic transition defines an accurate frequency, while a laser carries optical phase between atomic measurements. In optical lattice clocks, magic-wavelength confinement combines long interrogation times with the signal-to-noise advantage of many neutral atoms\cite{Tak05}. These clocks resolve fractional frequency shifts at the \(10^{-18}\) level\cite{McGrew18,Tak20,Bothwell22}, enabling measurements of gravitational-potential differences in the laboratory and the field\cite{Gro18,Tak20,Bothwell22} and searches for time-dependent signatures of new physics\cite{Kennedy20,Sanner19}. Low-noise lasers, stabilised to cryogenic silicon\cite{Kessler12,Matei17} or long ultra-low-expansion (ULE) glass cavities\cite{Haf15}, reduce the averaging time needed to resolve such shifts.

The conventional optical clock sequence is organised serially in time: an atomic ensemble is prepared, interrogated and detected before a new cycle begins. Preparation and readout interrupt the atoms' sensitivity to the laser, and periodic sampling aliases local-oscillator noise into the clock output through the Dick effect\cite{Santarelli98}. Zero-dead-time (ZDT) operation with two interleaved ensembles fills these gaps by keeping at least one ensemble sensitive to the laser\cite{Sch16,Liu25}.

Interleaved-ensemble ZDT operation has enabled extended Ramsey interrogation of a single-ion clock through differential spectroscopy\cite{Kim23}. Repeated cavity-based quantum-nondemolition measurements have improved laser phase coherence, enabling longer interrogation of a separate optical lattice clock\cite{Bow20}.
Continuous optical-frequency references have also been realised using thermal and transversely laser-cooled atomic beams\cite{Olson19Ca,Offer26}.

A moving magic-wavelength lattice combines continuous atomic renewal with trapped-atom spectroscopy\cite{Kat21,Nis26}. Longitudinal interrogation maps the clock sequence from time into space: different atoms occupy the preparation, interrogation and detection regions concurrently, while each atom encounters them sequentially as it travels through the apparatus. The lattice thereby serves both to confine atoms during spectroscopy and to transport them through a continuously operating clock. Continuous laser-frequency stabilisation using this architecture was proposed in Ref.~\cite{Kat21}.
Our previous work demonstrated hertz-wide Rabi spectra from continuously transported atoms\cite{Nis26}.

Here we demonstrate ZDT laser-frequency stabilisation using a single,
continuously transported stream of ${}^{88}$Sr atoms and a clock laser
prestabilised to a ULE cavity.
State-selective ionisation supplies an excitation signal every 20 ms. Using the ZDT-stabilised light, we record Ramsey fringes with dark times up to 12 s on an independent \(^{87}\mathrm{Sr}\) clock transition. Open-loop frequency reconstruction and closed-loop tracking provide complementary evaluations, reaching a fractional comparison instability of \(5\times10^{-18}\) after a few hundred seconds. We then quadruple the transport velocity, with an expected fourfold increase in the Rabi linewidth from \(1.45\,\mathrm{Hz}\), and suppress added frequency noise that gives the input light a \(1\times10^{-15}\) flicker floor. These operating modes separately demonstrate the narrow-linewidth discrimination and rapid atomic feedback needed for a compact two-zone clock\cite{Kat21} with a centimetre-scale reference cavity\cite{Davila17}.

\section*{Results}

\subsection{Zero-dead-time feedback from a continuous atomic stream}

\begin{figure}[!t]
\centering
\includegraphics[width=\linewidth]{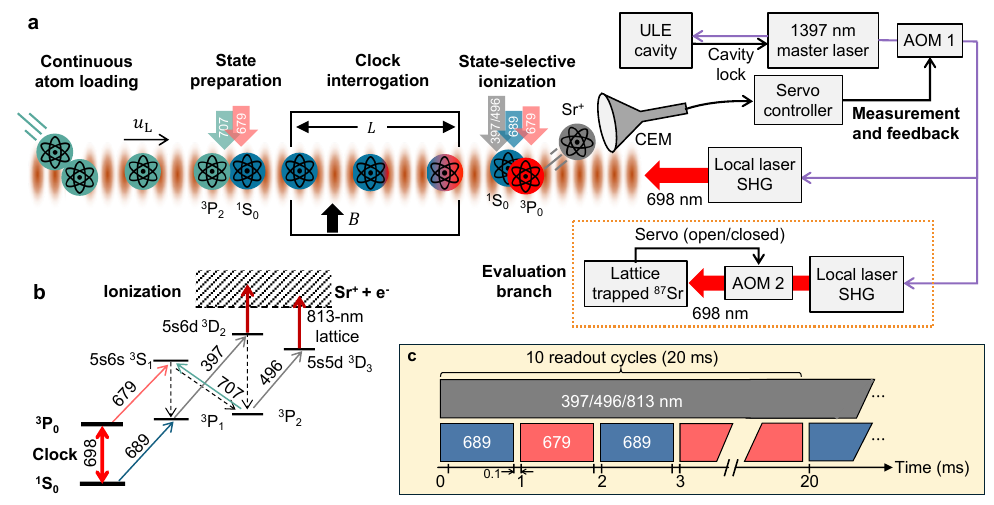}
\caption{\textbf{{ZDT clock architecture, \(^{87}\mathrm{Sr}\) evaluation branch and state-selective photoionisation readout.}}
\textbf{a,} A moving 813-nm magic-wavelength lattice continuously transports \(^{88}\mathrm{Sr}\) atoms through spatially separated loading, state-preparation, clock-interrogation and state-readout regions. Green, blue and red atoms denote \(^{3}\mathrm P_2\), \(^{1}\mathrm S_0\) and \(^{3}\mathrm P_0\), respectively. Different atoms occupy the regions concurrently, while each atom encounters them sequentially. A static magnetic field enables the magnetically induced {\(^{1}\mathrm S_0\leftrightarrow{}^{3}\mathrm P_0\)} transition. Here \(L\) denotes the effective interaction length inferred from the Rabi linewidth, and \(T_{\mathrm{int}}=L/u_{\mathrm L}\) is the corresponding effective interaction time, with \(u_{\mathrm L}\) the transport velocity. The 1397-nm master laser is stabilised to an ultra-low-expansion (ULE) glass cavity. AOM~1 applies the correction derived from the continuous \(^{88}\mathrm{Sr}\) readout.
The corrected light is transferred to two phase-locked local lasers and frequency doubled to 698 nm. All clock-light fibre links are phase stabilised by {fibre-noise cancellation}. AOM~2 controls the light used to probe the \(^{87}\mathrm{Sr}\) clock transition in the separate evaluation branch.
\textbf{b,} For ground-state readout, 689-nm light drives \(^{1}\mathrm S_0\rightarrow{}^{3}\mathrm P_1\),
while for excited-state readout, 679-nm light drives \(^{3}\mathrm P_0\rightarrow5s6s\,{}^{3}\mathrm S_1\).
{Atoms in \(^{3}\mathrm P_1\) and \(^{3}\mathrm P_2\)} are excited by 397- and 496-nm light to \(5s6d\,{}^{3}\mathrm D_2\) and \(5s5d\,{}^{3}\mathrm D_3\), respectively, where the 813-nm lattice field supplies the final photoionising photon.
\textbf{c,} The 397- and 496-nm beams and the 813-nm lattice field remain continuously applied, while the 689- and 679-nm selector beams alternate in 0.9-ms windows separated by 0.1-ms clearing intervals. Each 2-ms readout cycle yields one ground--excited count pair; ten cycles are summed to provide one normalised excitation measurement every 20 ms.
SHG denotes second-harmonic generation.}
\label{fig:nature_architecture}
\end{figure}

We use the transport architecture introduced in our previous work\cite{Nis26}. A moving magic-wavelength lattice at $\lambda_{\rm L}\approx$~813 nm carries ${}^{88}$Sr atoms successively through spatially separated regions for ultracold-atom preparation, clock interrogation and downstream state readout (Fig.~\ref{fig:nature_architecture}a), while different atoms occupy the three regions simultaneously to maintain a continuous atomic signal.
Typical atom flux was \(\phi\approx 5\times 10^4\,\mathrm{s^{-1}}\).
The 698-nm clock beam propagates along the lattice axis with linear polarisation parallel to a static magnetic field, which admixes \(^{3}\mathrm P_1\) character into \(^{3}\mathrm P_0\), enabling the magnetically induced {\(^{1}\mathrm S_0\leftrightarrow{}^{3}\mathrm P_0\)} transition in bosonic \(^{88}\mathrm{Sr}\) (Ref. \cite{Taichenachev06}).
Clock interrogation takes place inside a 12-mm-long, electrically grounded permalloy cylinder. Two straight wire segments inside the cylinder run parallel to the lattice axis and carry antiparallel currents, generating the transverse magnetic field (Methods).

{Downstream state-selective photoionisation uses 689- and
679-nm selector beams to address the ground $^{1}\mathrm S_0$ and excited $^{3}\mathrm P_0$ clock states,
respectively (Fig.~\ref{fig:nature_architecture}b).
{The 397- and 496-nm beams then excite atoms in
\(^{3}\mathrm P_1\) and \(^{3}\mathrm P_2\) to
\(5s6d\,{}^{3}\mathrm D_2\) and \(5s5d\,{}^{3}\mathrm D_3\), respectively.
The 813-nm transport lattice supplies the final photon for photoionisation
from either upper D state.} Alternating the selector beams yields
ion counts \(N_{\mathrm g}\) and \(N_{\mathrm e}\)
(Fig.~\ref{fig:nature_architecture}c), both recorded by a common channel electron
multiplier (CEM) with negligible detector background. The counts are accumulated
to obtain the normalised excitation probability
\(P=N_{\mathrm e}/(N_{\mathrm e}+N_{\mathrm g})\) every \(20\,\mathrm{ms}\),
suppressing the common-mode contribution of atomic-flux fluctuations. The
ionisation pathways, {selector-beam switching and count accumulation}, and finite cross-talk between the channels
are described in Methods and Extended Data Fig.~\ref{fig:crosstalk}.}
The total detected ion rate was \(R\approx3\times10^4\,\mathrm{s^{-1}}\), corresponding to an estimated effective detection efficiency of about 60\%.

The optical-frequency chain begins with a 1397-nm master laser Pound--Drever--Hall stabilised to {a 40-cm-long ULE cavity, which has a measured instability of \((1\text{--}2)\times10^{-16}\) at 1 s}. An acousto-optic modulator (AOM 1) controls the optical frequency before the light is {split into two branches for the \(^{88}\mathrm{Sr}\) ZDT clock and the independent \(^{87}\mathrm{Sr}\) clock transition}. It is used either to scan the laser frequency across the \(^{88}\mathrm{Sr}\) clock transition for spectroscopy or, in closed-loop operation, to apply the correction derived from the atomic signal. A local laser in each branch is phase locked to the corrected master light and frequency doubled to produce the 698-nm clock light. All clock-light delivery fibres are actively phase stabilised by {fibre-noise cancellation}\cite{Tak20}.

\subsection{{Readout noise, atomic response and feedback dynamics}}

\begin{figure}[!t]
\centering
\includegraphics[width=0.93\linewidth]{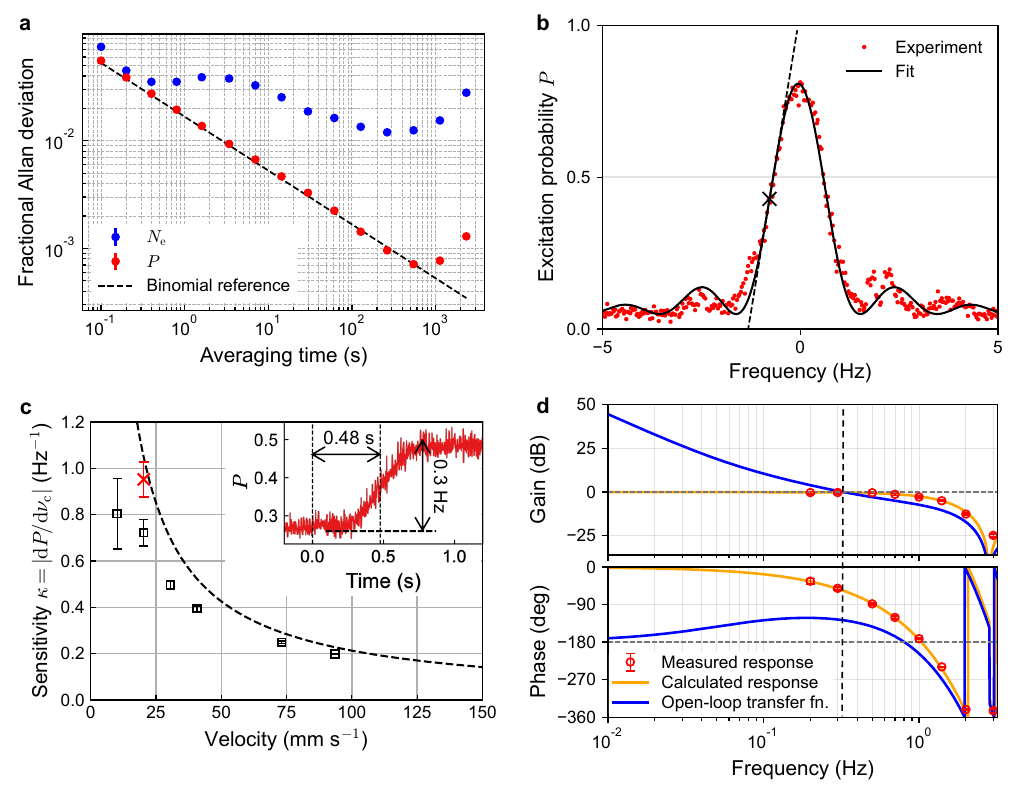}
\caption{\textbf{{Readout noise, atomic response and feedback dynamics.}}
\textbf{a,} Allan deviations of the relative excited-state count noise \(N_{\mathrm e}\) (blue) and the excitation probability \(P\) (red) for an incoherent diagnostic \(^{1}\mathrm S_0\)--\(^{3}\mathrm P_0\) mixture.
The dashed line is the binomial counting reference.
\textbf{b,} Excitation spectrum at the transport velocity \(u_{\mathrm L}=20.3\,\mathrm{mm\,s^{-1}}\). Red points show the measured excitation probability obtained from 20-ms averages.
The black solid curve is a finite-interaction-time Rabi fit to the
data, giving a full width at half maximum of $1.45(5)\,\mathrm{Hz}$.
The black cross marks the controller set point on the left shoulder, and the black dashed line is the local tangent.
\textbf{c,} Measured frequency sensitivity $\kappa$ versus lattice velocity for six frequency-step records. Error bars are standard errors propagated from the settled excitation plateaux; the dashed curve is the ideal Rabi sensitivity.
The red cross shows the sensitivity normalised by the measured
contrast $C$, giving $\kappa/C=0.95(8)\,\mathrm{Hz}^{-1}$.
The inset shows the excitation response to a frequency step at  \(u_{\mathrm L}=20.3\,\mathrm{mm\,s^{-1}}\); the arrow marks 0.48-s response delay.
{\textbf{d,} Bode plots for the same transport setting as in \textbf{b}.
Red open circles show the measured complex atomic response, and the orange
solid curves show the calculated Rabi response including the
transport delay. The blue curves show the open-loop transfer function that combines the calculated response with the digital PII controller. Its
low-frequency gain rises because of the integral terms. The
vertical dashed line marks the 0-dB frequency of 0.33 Hz, at which the phase
margin is \(52^\circ\). }}
\label{fig:nature_discriminator}

\end{figure}

{Figure~\ref{fig:nature_discriminator}a compares the Allan deviations of the relative ion counting noise for the excited-state \(N_{\mathrm e}\) (blue circles) and the relative excitation probability \(P\) (red circles). For this readout-noise test, we prepare an incoherent \(^{1}\mathrm S_0\)--\(^{3}\mathrm P_0\) mixture by 707-nm optical pumping of source-supplied \(^{3}\mathrm P_2\) atoms through \(5s6s\,{}^{3}\mathrm S_1\) before the atoms enter the clock-interrogation region. Atom-flux fluctuations remain in the blue circles, whereas normalisation suppresses their common-mode contribution, bringing the red circles close to the binomial counting reference over short and intermediate averaging times. The excess at the longest averaging times may partly reflect slow changes in the cross-talk fractions caused by fluctuations of the selector-beam intensities or detunings (Methods).}

We next determine how the transport velocity sets the frequency sensitivity and bandwidth of the feedback signal. The frequency difference \(\Delta\nu_{\mathrm L}\) between the counter-propagating lattice beams gives the transport velocity \(u_{\mathrm L}=\lambda_{\mathrm L}\Delta\nu_{\mathrm L}/2\). Setting \(\Delta\nu_{\mathrm L}=50\,\mathrm{kHz}\) gives the typical transport velocity \(u_{\mathrm L}=20.3\,\mathrm{mm\,s^{-1}}\).
Figure~\ref{fig:nature_discriminator}b shows the Rabi spectrum with a fitted full width at half maximum of \(\gamma_{\mathrm R}=1.45(5)\,\mathrm{Hz}\). Interpreting this linewidth in terms of an equivalent rectangular \(\pi\) pulse gives an effective interaction time \(T_{\mathrm{int}}=0.799/\gamma_{\mathrm R}=0.55(2)\,\mathrm{s}\). The corresponding effective interaction length, \(L=u_{\mathrm L}T_{\mathrm{int}}=11.2(4)\,\mathrm{mm}\), is about \(7\%\) shorter than the physical length of the permalloy cylinder, consistent with the finite spatial rise and fall of the magnetic field near the cylinder ends.

{The measured offset of \(4.8(4)\%\) is
comparable in magnitude to the ground-to-excited cross-talk of \(5.6(4)\%\) estimated by
the rate-equation model (Methods).}
{Near the selected left, positive-slope shoulder, a small change
{\(\delta\nu\)} in the clock-laser frequency \(\nu_{\mathrm c}\)
produces \(\delta P\simeq\kappa\,{\delta\nu}\), where
{\(\kappa=|{\rm d} P/{\rm d}\nu_{\mathrm c}|\)} is the frequency sensitivity
at {the operating point \(P_{\mathrm{set}}\approx0.42\), marked by
the cross in Fig.~\ref{fig:nature_discriminator}b}.}

{At \(u_{\mathrm L}=20.3\) mm s\(^{-1}\), we step the laser frequency by 0.30 Hz} and record the resulting change in excitation probability $P$ as shown in the inset of Fig.~\ref{fig:nature_discriminator}c, where the two steady excitation levels are used to determine the frequency sensitivity \(\kappa\). The same step-response records also give the response delay \(T_{\mathrm d}=0.483(3)\)~s.
Figure~\ref{fig:nature_discriminator}c summarises the measured sensitivity $\kappa$ (empty squares) for six transport velocities. The same data were used to analyse response delays \(T_{\mathrm d}=l/u_{\mathrm L}+T_0\), obtaining \(l=9.7(1)\) mm and \(T_0=8(5)\) ms. {The effective distance \(l\) agrees with the distance from the centre of the interrogation region to the state-selective ionisation beams (Fig.~1a).} {The offset \(T_0\) accounts for the mean delay associated with data acquisition and communication.}

{To design the feedback controller, we determine the transfer function
of the atomic interrogation and downstream readout. At \(u_{\mathrm L}=20.3\) mm s\(^{-1}\), we apply sinusoidal frequency modulation to measure the response
amplitude and phase (red open circles in Fig.~\ref{fig:nature_discriminator}d).
The measured response agrees with the calculated finite-time Rabi response including the transport delay (orange solid curves).
Based on this calculated response, we design the
digital proportional--integral--integral (PII) controller. The blue curves show
the resulting open-loop transfer function, obtained by combining the calculated Rabi response
with the PII controller. The nominal open-loop gain reaches 0 dB at 0.33 Hz, where
the phase margin is \(52^\circ\).  The two integral terms provide high gain at
low frequencies, while the 0-dB frequency lies below the roll-off of the atomic response, retaining phase margin in the presence of the transport delay. We close
the frequency-control loop by applying the PII correction through AOM~1 to operate the ZDT clock;
implementation and tuning details are given in Methods.}

\subsection{{Ramsey spectroscopy on the \(^{87}\mathrm{Sr}\) clock transition}}

\begin{figure}[p]
\centering
\includegraphics[width=0.96\linewidth,pagebox=cropbox,clip]{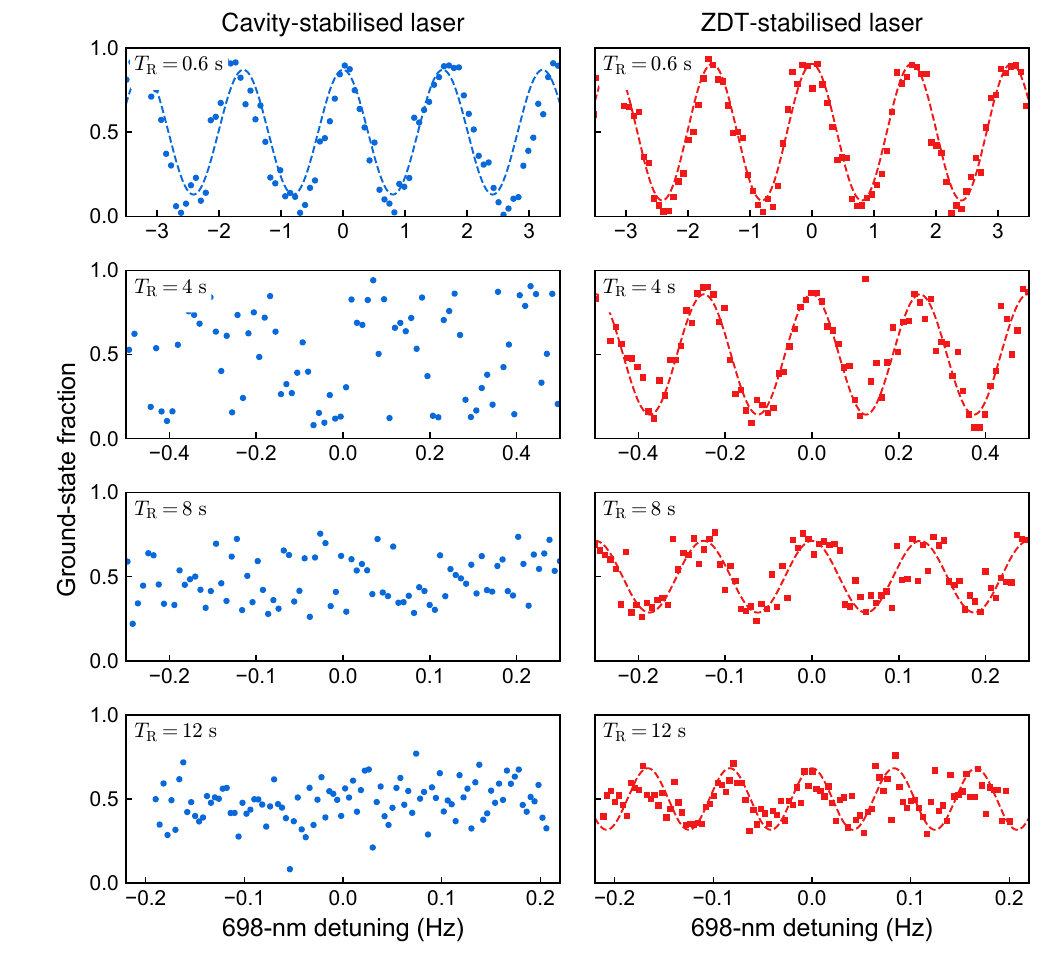}
\caption{\textbf{Ramsey spectroscopy with and without ZDT feedback.}
{Ramsey spectra on the \(^{87}\mathrm{Sr}\) clock transition were recorded} at \(T_{\mathrm R}=0.6\), \(4\), \(8\) and \(12\,\mathrm{s}\), from top to bottom. The left and right
{columns show interrogation with cavity-prestabilised light alone and with
additional ZDT atomic feedback, respectively;} blue circles and red squares are the measured {ground-state
fractions}. {AOM~2 scans the 698-nm probe detuning.}
At longer dark times, frequency jitter of the cavity-stabilised laser shifts the fringe during the scan and prevents a reproducible pattern
against the programmed detuning. ZDT feedback suppresses these excursions and
produces resolved fringes up to \(T_{\mathrm R}=12\) s. The resolved fringe demonstrates a usable frequency reference throughout the sequential scan (Methods). Dashed curves are Ramsey-model guides.
}
\label{fig:nature_ramsey}
\end{figure}

\leavevmode{Figure~\ref{fig:nature_ramsey} shows Ramsey spectra of the
\({}^{1}\mathrm S_0(m_F=+9/2)\leftrightarrow{}^{3}\mathrm P_0(m_F=+9/2)\) clock \(\pi\) transition
of \(^{87}\mathrm{Sr}\) atoms held in a separate optical lattice, recorded at Ramsey dark times
\(T_{\mathrm R}=0.6\), 4, 8 and 12 s, from top to bottom.} Blue circles in the
left column were obtained with cavity stabilisation alone, whereas red
squares in the right column were obtained with ZDT feedback engaged.

{Both conditions resolve the \(T_{\mathrm R}=0.6\)-s {Ramsey fringe}. At
longer dark times, the cavity-only records retain a peak-to-peak Ramsey
excitation amplitude, but clock-laser frequency jitter shifts the fringe during
the scan, so the excitation is no longer a reproducible function of the
programmed detuning. This phase-insensitive peak-to-peak amplitude is the
observable used to characterise intrinsic atomic coherence in
Ref.~\cite{Kim25}.}
With ZDT feedback, we resolve Ramsey fringes at \(T_{\mathrm R}=12\) s over a sequential scan lasting approximately 1310 s, demonstrating that the stabilised light remains a usable frequency reference throughout the scan.

\begin{figure}[!t]
\centering
\includegraphics[width=0.98\linewidth,pagebox=cropbox,clip]{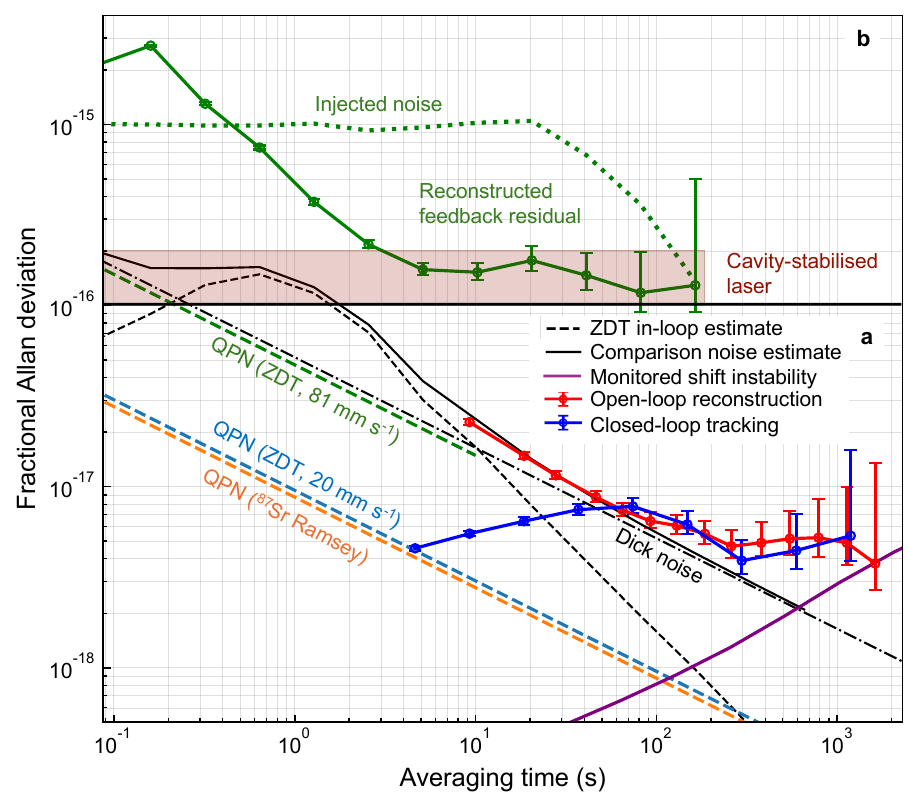}
\caption{\textbf{Allan deviations of ZDT-stabilised light and high-speed atomic feedback.}
The axes are shared across the divider at \(10^{-16}\).
\textbf{a,} Lower panel:
Frequency comparison at \(u_{\mathrm L}=20.3\,\mathrm{mm\,s^{-1}}\) with
the Zeeman-averaged \(^{87}\mathrm{Sr}\) atomic reference, using a 4-s Ramsey dark time and a 4.6-s cycle.
Red circles show open-loop reconstruction; blue circles show closed-loop AOM 2 tracking.
The black solid curve is the quadrature sum of the ZDT in-loop
estimate (black dashed), Dick noise (black dash-dotted), and QPN of the \(^{87}\mathrm{Sr}\) reference and
ZDT clock (orange and blue dashed).
The purple curve shows the instability estimated from monitored systematic shifts (Methods and Extended Data Fig.~\ref{fig:systematic_stability}).
\textbf{b,} Upper panel: high-speed feedback at
\(u_{\mathrm L}=81.3\,\mathrm{mm\,s^{-1}}\), with an expected fourfold increase in Rabi linewidth.
The green dotted curve shows the injected noise.
Green circles show the reconstructed
feedback residual, obtained by summing the injected noise and atomic-feedback
correction relative to the original ULE-stabilised light.
The shaded band indicates the original clock laser's measured instability;
the green dashed line gives the high-speed ZDT-QPN estimate. Error bars
show approximate asymmetric \(68.27\%\) confidence intervals (Methods).}
\label{fig:nature_stability}

\end{figure}

\paragraph{Two complementary evaluations of the ZDT-stabilised light}
{
We use an independent ${}^{87}$Sr atomic reference to evaluate
frequency fluctuations of the light stabilised by the ${}^{88}$Sr
ZDT clock at $u_L=20.3\,\mathrm{mm\,s}^{-1}$ (Fig.~\ref{fig:nature_stability}a).
Magnetic-field fluctuations shift
{the $^{87}\mathrm{Sr}$ $m_F=\pm9/2$ clock transitions} in opposite directions
and {may appear as light-frequency fluctuations if
only one transition is measured}. We therefore probe both transitions to separate
{light-frequency changes from first-order Zeeman fluctuations that are slow
compared with the alternating-cycle time}. Both comparison
modes use a Ramsey dark time {$T_{\mathrm R}=4\,\mathrm{s}$} with a 4.6-s cycle time.
}

For the open-loop data (red circles), successive 4.6-s cycles probe opposite inner shoulders of the $m_F=\pm9/2$
Ramsey fringes. We reconstruct the corresponding frequency offsets from the measured ground-state fractions and average them to suppress a static first-order Zeeman shift, yielding one comparison sample every 9.2 s (Methods and Extended Data Fig.~\ref{fig:dual_shoulder}).

{For the closed-loop data (blue circles),} {the $^{87}\mathrm{Sr}$ Ramsey servo tracks} the {ZDT-stabilised light} through
AOM 2 using {a rolling four-point Ramsey error signal formed from measurements on both shoulders of
both} \(m_F=\pm9/2\) transitions. Once the servo has responded over several tens
of seconds, the AOM 2 correction records the frequency difference between the
incoming {ZDT-stabilised light} and {the Zeeman-averaged $^{87}\mathrm{Sr}$ clock-transition frequency}.

The two modes are therefore complementary: {open-loop reconstruction directly measures the frequency difference
at averaging times of tens of seconds}, whereas closed-loop
tracking provides the more reliable long-term record beyond about 100 s, where
slow drift of the ZDT-light out of the Ramsey shoulder becomes a concern for the open-loop evaluation.

The black solid curve in Fig.~\ref{fig:nature_stability}a shows the comparison-noise estimate
described in the caption. The open-loop reconstruction is consistent
with this estimate at short and intermediate averaging times. Once the
\(^{87}\mathrm{Sr}\) tracking servo has responded, the closed-loop record
agrees with the open-loop comparison; its shorter-time values are affected
by the servo response and rolling four-point error signal. Beyond
$\approx 300$ s, the measured instability levels off near \(5\times10^{-18}\), above
the comparison-noise estimate. The long-time plateau is broadly consistent with the estimated instability from monitored systematic shifts indicated by the purple curve (see Methods).

\subsection{{High-speed operation with a broader Rabi linewidth}}

{The velocity dependence in Fig.~\ref{fig:nature_discriminator}c
{suggests} a direct way to trade frequency sensitivity for response speed. To
demonstrate a high-speed operating mode, we used the same interrogation region and increased the transport velocity fourfold, from
\(20.3\) to \(81.3\,\mathrm{mm\,s^{-1}}\). For the same effective interaction length \(L\), this increases
the Rabi linewidth and nominal feedback capture range
by approximately a factor of four.

Figure~\ref{fig:nature_stability}b shows this high-speed test above the independent evaluation in panel a, with common axes.
We used AOM~1, placed at the output of the master laser, to apply
synthetic flicker-frequency noise with a nominal fractional Allan-deviation floor of \(1\times10^{-15}\). The green dotted curve shows the Allan deviation of the finite injected record.
{AOM~1 also applies the atomic-feedback correction. At each 20-ms update, the sum of the injected shift and servo correction gives the reconstructed residual relative to the original ULE-cavity-stabilised light (Methods).}
The green open circles show the Allan deviation of the reconstructed feedback residual.
The data demonstrate suppression of this tested synthetic-noise realisation and the short-term feedback performance of the high-speed mode.}

\section*{Discussion}
\setlength{\parskip}{2pt}

Building on our previous demonstration of uninterrupted spatial
spectroscopy\cite{Nis26}, we close the frequency-control loop with a single,
continuously transported \(^{88}\mathrm{Sr}\) stream to realise a ZDT optical
lattice clock.
Closing the atomic loop suppresses
clock-laser frequency jitter sufficiently {for us to record Ramsey fringes with \(T_{\mathrm R}=12\) s on the \(^{87}\mathrm{Sr}\) clock transition},
while the two
complementary evaluation modes constrain the {instability}
of the {ZDT-stabilised light} to the mid-\(10^{-18}\) range {after a few
hundred seconds of averaging}.

An independent ZDT evaluation clock would remove the Dick-noise contribution of the present periodic interrogation and enable a direct test of continuous-stream stability. Longer uninterrupted comparisons with reduced systematic-shift fluctuations would test the range over which the residual laser-noise averages as \(1/\tau\), before quantum projection noise becomes dominant.

At the longest averaging times, the measured instability exceeds the comparison-noise estimate and is comparable in magnitude to the instability estimated from monitored frequency shifts.
Reducing these environmental and light-induced shift fluctuations is therefore the next priority for improving long-term stability, including tighter control of the blackbody-radiation environment, scattered light and laser intensities. The estimated BBR contribution reaches the mid-\(10^{-18}\) level at \(10^4\) s (Methods and Extended Data Fig.~\ref{fig:systematic_stability}), making it relevant at longer averaging times. In addition, feedback from a single shoulder of the \(^{88}\mathrm{Sr}\) Rabi line can convert slow changes in the line shape or state readout into apparent frequency errors.

The laser carries optical phase, while continuously renewed atoms in a magic-wavelength lattice provide uninterrupted frequency discrimination. Spatially separated zones can assign rapid stabilisation and high-resolution spectroscopy to different parts of one atomic stream\cite{Kat21}. A short zone with a broad Rabi linewidth would suppress the \(10^{-15}\)-level fluctuations of a centimetre-scale reference cavity\cite{Davila17}, allowing a longer zone to provide narrow-linewidth discrimination and low quantum projection noise. The analysis in Ref.~\cite{Kat21} predicts \(10^{-18}\)-level stability within several hundred seconds.

The present experiments demonstrate these functions in separate operating modes, using one interaction zone and a laboratory-scale ULE cavity. Combining the zones along one atomic stream requires different interaction lengths at a common transport velocity. Because photoionisation destroys the atoms, non-destructive clock-state detection after the first zone\cite{Vallet17} would be needed so that atoms remain trapped, can be re-prepared and continue into the second zone.

Combining continuous atomic feedback with a compact laser reference would make precision clocks easier to install and field-deployable. With systematic shifts controlled at the \(10^{-18}\) level, such instruments could enable centimetre-scale relativistic geodesy and provide stable local references for distributed timing networks. This would extend continuously operating optical clocks beyond dedicated laboratories to the locations where their precision is needed.
\setlength{\parskip}{8pt}

\clearpage
\begingroup
\renewcommand{\refname}{}
\section*{References}
\setlength{\parskip}{2pt}
\raggedright
\sloppy
\bibliographystyle{naturemag}
\bibliography{references}
\endgroup

\clearpage
\begin{methods}
\subsection{{Atomic source, transport and interrogation}}

The ZDT optical lattice clock used ultracold
\(^{88}\mathrm{Sr}\) atoms
transported in a moving optical lattice. The atom source used continuous
outcoupling\cite{Tak23} and narrow-line Sisyphus cooling\cite{Che25}. The
transport and interrogation apparatus are described in Ref.~\cite{Nis26}.
Before clock interrogation, upstream 707- and 679-nm light pumped atoms from
the metastable \(^{3}\mathrm{P}_{2}\) state to \(^{1}\mathrm{S}_{0}\). For
counter-propagating lattice beams at the magic wavelength
\(\lambda_{\mathrm L}\approx813\,\mathrm{nm}\) and
frequency difference \(\Delta\nu_{\mathrm L}\), the lattice moved at
\(u_{\mathrm L}=\lambda_{\mathrm L}\Delta\nu_{\mathrm L}/2\). Unless
otherwise stated, the lattice velocity was
\(u_{\mathrm L}=20.3\,\mathrm{mm\,s^{-1}}\), which is given by
\(\Delta\nu_{\mathrm L}=50\,\mathrm{kHz}\).

The atoms entered a clock-interrogation region enclosed by a 12-mm-long, electrically grounded permalloy cylinder. The 698-nm clock beam propagated along the lattice axis,
linearly polarised parallel to a static magnetic field that enabled the
magnetically induced \(^{1}\mathrm S_0\leftrightarrow{}^{3}\mathrm P_0\) clock
transition\cite{Taichenachev06}. Two straight wire segments inside the cylinder ran parallel to the lattice axis and carried antiparallel currents, generating the transverse magnetic field.
We define the effective interaction time \(T_{\mathrm{int}}=0.799/\gamma_{\mathrm R}\) using the linewidth relation for an equivalent rectangular \(\pi\) pulse, and the corresponding effective interaction length as \(L=u_{\mathrm L}T_{\mathrm{int}}\).
At \(u_{\mathrm L}=20.3\,\mathrm{mm\,s^{-1}}\), the fitted linewidth gives
\(T_{\mathrm{int}}=0.55(2)\,\mathrm{s}\) and \(L=11.2(4)\,\mathrm{mm}\).
For the high-speed synthetic-noise record in Fig.~\ref{fig:nature_stability}b at \(u_{\mathrm L}=81.3\,\mathrm{mm\,s^{-1}}\), assuming the same effective length gives \(T_{\mathrm{int}}\approx0.138\,\mathrm{s}\) and hence an estimated Rabi linewidth of \(5.8\,\mathrm{Hz}\), approximately four times the value at \(u_{\mathrm L}=20.3\,\mathrm{mm\,s^{-1}}\).
For the velocity-dependent transport
measurements, \(u_{\mathrm L}\) was varied from
\(10.2\) to \(93.5\,\mathrm{mm\,s^{-1}}\).
The peak clock intensity was approximately \(90\,\mathrm{mW\,cm^{-2}}\) and \(300\,\mathrm{mW\,cm^{-2}}\) for \(u_{\mathrm L}=20.3\,\mathrm{mm\,s^{-1}}\) and \(u_{\mathrm L}=81.3\,\mathrm{mm\,s^{-1}}\), respectively, and the magnetic field was adjusted at each
velocity to give an approximately \(\pi\) pulse.

\noindent{\textit{Optical reference and frequency convention.}} {The 1397-nm master laser was Pound--Drever--Hall stabilised to a
40-cm-long ultra-low-expansion (ULE) cavity. The prestabilised light had a measured
fractional-frequency instability of \((1\text{--}2)\times10^{-16}\) at 1 s.
An acousto-optic modulator (AOM~1) was placed downstream of the
cavity-stabilisation loop and before splitting the clock light, so that its
frequency shift was applied to both branches.
Frequency corrections, controller gains and
sensitivities are quoted as equivalent changes of the 698-nm optical
frequency; this convention includes the factor of two from frequency doubling
of the 1397-nm light.}

\subsection{State-selective ionisation readout}

\noindent\textit{Detection principle.}
Ground- and excited-state atoms were selected by 689-nm excitation of \(^{1}\mathrm S_0\rightarrow{}^{3}\mathrm P_1\) and 679-nm excitation of \(^{3}\mathrm P_0\rightarrow5s6s\,{}^{3}\mathrm S_1\), respectively (Fig.~\ref{fig:nature_architecture}b,c). Decay from \(^{3}\mathrm S_1\) populated \(^{3}\mathrm P_1\) and \(^{3}\mathrm P_2\). Continuously applied 397- and 496-nm light excited these states to \(5s6d\,{}^{3}\mathrm D_2\) and \(5s5d\,{}^{3}\mathrm D_3\), from which the 813-nm transport lattice photoionised the atoms. Radiative return to \(^{3}\mathrm P_1\) or \(^{3}\mathrm P_2\) allowed re-excitation, and both channels were counted by the same CEM. The lattice intensity was \(160\,\mathrm{kW\,cm^{-2}}\), corresponding to \(U=600E_{\mathrm R}\), with \(E_{\mathrm R}\) the lattice recoil energy. The estimated Rabi frequencies \(\Omega/(2\pi)\) for the 397-, 496-, 689- and 679-nm lasers were 8.10 MHz, 36.8 MHz, 18.1 kHz and 53.5 kHz, respectively; Extended Data Fig.~\ref{fig:crosstalk} gives the corresponding angular frequencies.

Each \(0.9\)-ms selector window was followed by a \(0.1\)-ms clearing
interval, giving one ground--excited pair every \(2\,\mathrm{ms}\)
(Fig.~\ref{fig:nature_architecture}c).
For feedback, ion counts from ten consecutive pairs were summed into
\(N_{\mathrm g}\) and \(N_{\mathrm e}\). The excitation probability
\(P=N_{\mathrm e}/(N_{\mathrm e}+N_{\mathrm g})\) was evaluated and supplied
to the controller every \(20\,\mathrm{ms}\).
The dark-count
rate was of order \(10^{-1}\,\mathrm{s^{-1}}\), more than four orders of
magnitude below the typical ion-count rate of order
\(10^4\,\mathrm{s^{-1}}\).

\noindent{\textit{Cross-talk model.}}
{Competing radiative pathways can transfer population
between the two readout channels. Here, \(\eta_{ij}\) denotes
the fraction of atoms initially in clock state \(i\) that contributes to
the other readout channel \(j\). The measured counts are related to the populations
before readout cross-talk by
\begin{equation}
\label{eq:readout_crosstalk_counts}
\begin{aligned}
N_{\mathrm g}&=N_{\mathrm g}^{(0)}(1-\eta_{\mathrm g\mathrm e})
+N_{\mathrm e}^{(0)}\eta_{\mathrm e\mathrm g},\\
N_{\mathrm e}&=N_{\mathrm e}^{(0)}(1-\eta_{\mathrm e\mathrm g})
+N_{\mathrm g}^{(0)}\eta_{\mathrm g\mathrm e},
\end{aligned}
\end{equation}
where \(N_{\mathrm g}^{(0)}\) and \(N_{\mathrm e}^{(0)}\) denote the expected ion counts in the absence of readout cross-talk, with the common detection efficiency absorbed into these quantities.
Ground-to-excited cross-talk
\(\eta_{\mathrm g\mathrm e}\) occurs when radiative cascades from
\(5s6d\,{}^{3}\mathrm D_2\) populate \(5s5p\,{}^{3}\mathrm P_0\),
predominantly through pathways involving either
\(5s6p\,{}^{3}\mathrm P_1\rightarrow5s6s\,{}^{3}\mathrm S_1\) or
\(5s6p\,{}^{3}\mathrm P_1\rightarrow5s4d\,{}^{3}\mathrm D_1\)
(Extended Data Fig.~\ref{fig:crosstalk}a).
Excited-to-ground cross-talk \(\eta_{\mathrm e\mathrm g}\) occurs when
population reaches \(^{1}\mathrm S_0\) before ionisation, either by
\(^{3}\mathrm P_1\rightarrow{}^{1}\mathrm S_0\) spontaneous decay or
through the residual
\(5s6d\,{}^{3}\mathrm D_2\rightarrow5s5p\,{}^{1}\mathrm P_1
\rightarrow5s^2\,{}^{1}\mathrm S_0\) cascade
(Extended Data Fig.~\ref{fig:crosstalk}b).}
The available atomic data provide only an upper limit for the \(^{3}\mathrm D_2\rightarrow{}^{1}\mathrm P_1\) rate\cite{Kiruga26}, so the cross-talk estimates are conditional on the nominal rate set.

Excitation rates used in the model are calculated from the Rabi
frequencies and the detunings. The rate-equation model includes
radiative transfer between the two excitation cycles through the
pathways shown in Extended Data Fig.~1.
The model uses the D-state photoionisation rate
\(\Gamma_{\mathrm{ion}}=0.8(2)\times10^6\,\mathrm{s^{-1}}\) at
\(U=600E_{\mathrm R}\) inferred from measured
\(^{3}\mathrm D_3\) ionisation dynamics.
{Under continuous selector illumination, the model gives}
\(\bar{\eta}_{\mathrm g\mathrm e}=5.6(4)\%\) and
\(\bar{\eta}_{\mathrm e\mathrm g}=4(2)\%\).
{We calculated the quoted standard uncertainties by first-order error propagation, assuming independent uncertainties in the radiative rates and $\Gamma_{\mathrm{ion}}$.}
Because the ionisation dynamics are faster than the 0.9-ms selector window,
we approximate the cross-talk fractions in the alternating readout by their
steady-state values,
\(\eta_{\mathrm g\mathrm e}\simeq\bar{\eta}_{\mathrm g\mathrm e}\) and
\(\eta_{\mathrm e\mathrm g}\simeq\bar{\eta}_{\mathrm e\mathrm g}\).

\noindent\textit{Readout noise.}
For Fig.~\ref{fig:nature_discriminator}a, 707-nm pumping of source-supplied \(^{3}\mathrm P_2\) atoms through \(5s6s\,{}^{3}\mathrm S_1\) prepared an incoherent clock-state mixture. The record, analysed in 0.1-s samples, had mean excitation probability \(p=\langle P\rangle=0.221\) and total detected rate \(R=1.26\times10^4\,\mathrm{s^{-1}}\). The branching ratios predict an initial excited-state fraction \(p_0=0.254\). Lattice-induced \(^{3}\mathrm P_0\rightarrow{}^{3}\mathrm P_1\rightarrow{}^{1}\mathrm S_0\) Raman transfer\cite{Dol25} and stray-461-nm-induced ground-state loss\cite{Nis26} during the approximately 0.75-s transport can change this fraction. Readout cross-talk and possible state-dependent ion-count yields beyond the common-efficiency model can also contribute. The fractional binomial reference was \(\sigma_{P,\mathrm{bin}}(\tau)/p=p^{-1}\sqrt{p(1-p)/(R\tau)}\). Although fixed cross-talk preserves the total count, slow changes in selector intensity or detuning can vary the cross-talk fractions and contribute to the long-time excess in Fig.~\ref{fig:nature_discriminator}a.

\subsection{{Atomic response measurement and modelling}}

{We characterised the excitation-probability slope and
complex frequency response before constructing the feedback model.
The excitation contrast was defined as \(C=P_{\mathrm{max}}-P_{\mathrm{min}}\). We took the
shoulder set point \(P_{\mathrm{set}}=(P_{\mathrm{max}}+P_{\mathrm{min}})/2\).

\noindent{\textit{Rabi spectrum.}}
The spectrum in Fig.~\ref{fig:nature_discriminator}b measured at \(u_{\mathrm L}=20.3\,\mathrm{mm\,s^{-1}}\) was  fitted to a
square-pulse Rabi profile with contrast \(C=0.76(1)\) and effective linewidth \(\gamma_{\rm R}=1.45(5)\,\mathrm{Hz}\), using unbinned 20-ms samples.
Taking the rectangular-\(\pi\)-pulse linewidth relation, the fitted width corresponds to \(T_{\mathrm{int}}=0.55(2)\,\mathrm{s}\) and \(L=11.2(4)\,\mathrm{mm}\).
The inferred length is about 7\% shorter than the physical cylinder length, consistent
with the finite spatial rise and fall of the magnetic field near its ends.
The fitted Rabi profile gives a local slope of \(\kappa_{\mathrm{fit}}=0.79(3)\,\mathrm{Hz^{-1}}\) at the shoulder set point \(P_{\mathrm{set}}=0.42\) marked by the cross, with the dashed line showing the corresponding local tangent.
Across three spectra acquired on different dates, the off-resonant
offsets had a mean 4.8(4)\% with the uncertainty given by a sample standard deviation.

\noindent{\textit{Frequency sensitivity determined by a step response.}} For each velocity, the experimental slope shown in
Fig.~\ref{fig:nature_discriminator}c was obtained from the settled plateaux of
a frequency-step record,
\begin{equation}
\label{eq:step_slope}
\kappa=\left|
\frac{\overline{P}_{\mathrm{high}}-\overline{P}_{\mathrm{low}}}
{\Delta\nu_{\mathrm{step}}}\right|,
\end{equation}
where \(\Delta\nu_{\mathrm{step}}\) is the applied step magnitude for each record.
The plateau standard errors were propagated to the uncertainty of \(\kappa\).
For the record  at \(u_{\mathrm L}=20.3\,\mathrm{mm\,s^{-1}}\) with
\(\Delta\nu_{\mathrm{step}}=0.30\,\mathrm{Hz}\) (Fig.~2c, inset), 22 rising
edges were aligned and averaged, giving
\(\kappa=0.72(6)\,\mathrm{Hz^{-1}}\), in agreement with the value inferred independently from the Rabi spectrum fit.
For an ideal rectangular \(\pi\) pulse with unit contrast, the frequency sensitivity is \(\kappa_0=1.90T_{\mathrm{int}}=1.90L/u_{\mathrm L}\).

At lower transport velocities, the longer interrogation time increases contrast loss from lattice-induced photon scattering\cite{Dorscher2018-ib} and residual 461-nm cooling light\cite{Nis26}.
At \(u_{\mathrm L}=20.3\,\mathrm{mm\,s^{-1}}\), normalising the measured sensitivity by the fitted contrast \(C=0.76(1)\) gives \(\kappa/C=0.95(8)\,\mathrm{Hz^{-1}}\) (red cross in Fig.~\ref{fig:nature_discriminator}c).
This is consistent with the ideal sensitivity \(\kappa_0=1.05(4)\,\mathrm{Hz^{-1}}\) indicated by the dashed curve.

\noindent{\textit{Complex frequency response.}}
At \(u_{\mathrm L}=20.3\,\mathrm{mm\,s^{-1}}\), we characterised the atomic frequency response (Fig.~\ref{fig:nature_discriminator}d)
by applying a sinusoidal frequency modulation \(\delta\nu_{\mathrm{inj}}(t)=A_{\nu}\cos(2\pi f t)\) with AOM~1,
where \(A_{\nu}=0.15\,\mathrm{Hz}\) is the frequency-modulation amplitude.
We sampled excitation probability \(P\) every \(20\,\mathrm{ms}\) for approximately \(200\,\mathrm{s}\) at each modulation frequency.
Each record was divided into ten \(20\,\mathrm{s}\) blocks, and each block was fitted at the applied frequency to
\begin{equation}
\label{eq:response_fit}
P_k(t)=c_k+a_k\cos(2\pi f t)+b_k\sin(2\pi f t),
\end{equation}
where \(c_k\) describes the local baseline for block \(k\).
The complex response for each block
was defined as
\begin{equation}
\label{eq:atomic_response}
G_k(f)=\frac{a_k-i b_k}{\kappa A_{\nu}},
\end{equation}
where \(\kappa=0.72(6)\,\mathrm{Hz^{-1}}\) is the frequency sensitivity measured
from the frequency-step record at the same transport setting. The response at
each frequency was obtained by averaging the complex responses over the 20-s
blocks.
Red circles in Fig.~\ref{fig:nature_discriminator}d show the magnitude and phase of \(G(f)\). Error bars indicate 95\% confidence
intervals obtained by bootstrap resampling of the 20-s block responses with
replacement.

\noindent{\textit{Rabi sensitivity model.}} For comparison with the measured response, we calculated the Rabi sensitivity function\cite{Santarelli98} for the excitation probability \(P\) as
\begin{equation}
\label{eq:response_theory}
g(t)=
-\frac{1}{2}\,\frac{\Omega_\mathrm{R}^2\Delta}{\Omega_{\rm eff}^3}
\left[
\sin(\Omega_{\rm eff}T_{\mathrm{int}})
-\sin(\Omega_{\rm eff}t)
-\sin\{\Omega_{\rm eff}(T_{\mathrm{int}}-t)\}
\right],
\end{equation}
where \(0\le t\le T_{\mathrm{int}}\) with  \(T_{\mathrm{int}}\) the interaction time, \(\Omega_\mathrm{R}\) is the
clock-transition angular Rabi frequency, \(\Delta\) is the angular detuning
from resonance, and \(\Omega_{\rm eff}=\sqrt{\Omega_\mathrm{R}^2+\Delta^2}\) is the effective Rabi frequency.
The corresponding complex response \(G_{\mathrm{th}}(f)\) is obtained by Fourier transforming \(g(t)\), multiplying by \(\exp(-i2\pi fT_{\mathrm{det}})\), and normalising by the zero-frequency transform \(\int_0^{T_{\mathrm{int}}}g(t)\,\mathrm{d}t\).
Here \(T_{\mathrm{det}}\) is the delay from the end of interrogation until the excitation-probability signal is available for feedback, including atomic transport, readout and communication delays.
The measured total delay \(T_{\mathrm d}=0.483(3)\,\mathrm{s}\) gives \(T_{\mathrm{det}}=T_{\mathrm d}-T_{\mathrm{int}}/2\approx0.21(1)\,\mathrm{s}\).
Taking \(\Omega_{\mathrm R}=\pi/T_{\mathrm{int}}\) and \(|\Delta|=0.799\pi/T_{\mathrm{int}}\), corresponding to the half-maximum operating point, the calculated response is shown by the orange curve
in Fig.~\ref{fig:nature_discriminator}d.

\subsection{{PII feedback simulation and tuning}}

{We modelled continuous atomic feedback using the
measured response and Rabi model characterised above.}

\noindent{\textit{Error signal and PII controller.}}
To account for the reduced excitation contrast, we used the
normalised controller error
$\varepsilon_j=(P_j-P_{\mathrm{set}})/C$,
where $j$ indexes updates separated by $\Delta t=20\,\mathrm{ms}$.
Its quasi-static frequency sensitivity on the selected positive-slope
shoulder is $\mathrm{d}\varepsilon/\mathrm{d}\nu_c=\kappa/C$.
A discrete proportional--integral--integral (PII) controller updated two integral states, $x_{1,j}$ and $x_{2,j}$, representing the first and second time integrals of the normalised error, respectively, according to
\begin{equation}
\label{eq:pii_states}
\begin{aligned}
x_{1,j}&=x_{1,j-1}+\Delta t\,\varepsilon_j,\\
x_{2,j}&=x_{2,j-1}+\Delta t\,x_{1,j},
\end{aligned}
\end{equation}
and set the AOM frequency correction \(\delta\nu_{\mathrm{corr},j}\) to
\begin{equation}
\label{eq:pii_output}
\delta\nu_{\mathrm{corr},j}
=
K_{\mathrm{P}}
\left(
\varepsilon_j
+\frac{x_{1,j}}{T_{\mathrm{I}}}
+\frac{x_{2,j}}{T_{\mathrm{I}}T_{\mathrm{II}}}
\right)
\end{equation}
where $K_{\mathrm{P}}$ is the proportional gain, and
$T_{\mathrm{I}}$ and $T_{\mathrm{II}}$ are the integration time
constants. On the selected positive-slope shoulder,
$K_{\mathrm{P}}<0$ provides negative feedback.

\noindent{\textit{Laser-noise input.}} The local-oscillator noise model used as input to the simulation was derived from an excitation-error record acquired at \(u_{\mathrm L}=40.6\,\mathrm{mm\,s^{-1}}\) with the laser prestabilised to the cavity and atomic feedback disabled.
The corresponding equivalent frequency error was
\begin{equation}
\label{eq:frequency_error}
\delta\nu_{\mathrm{err},j}
=\frac{P_j-P_{\mathrm{set}}}{\kappa},
\end{equation}
using the experimentally determined  sensitivity \(\kappa=0.39(1)\,\mathrm{Hz^{-1}}\). A linear drift was removed before calculating the Welch spectrum, which was corrected for the finite atomic response. For a response \(G(f)\) normalised at zero frequency, the inferred frequency-noise PSD is the excitation-derived PSD divided by \(|G(f)|^2\); the corresponding ASD is its square root. The response depends on the transport setting through \(T_{\mathrm{int}}\).

The resulting frequency-noise spectrum was fitted by a sum of white, flicker and random-walk frequency-noise components together with narrow technical resonances, and the fitted noise model was used to generate the simulated LO-frequency fluctuations. Finally, the removed linear drift was added to the simulated time series.

\noindent\textit{Feedback simulation and validation.}
The simulation used the experimental PII controller and parameter values specified below.
The simulation included binomial counting fluctuations corresponding to the QPN level given by Eq.~\ref{eq:qpnZDT}, with a total detected ion rate of \(R=3\times10^4\,\mathrm{s^{-1}}\).
The simulated excitation error was converted to equivalent frequency error using Eq.~\ref{eq:frequency_error}, with \(C_{\mathrm{sim}}=1\) and \(\kappa_{\mathrm{sim}}=1.90T_{\mathrm{int}}\) for the ideal two-level signal.
For comparison, the measured in-loop excitation-error record at \(u_{\mathrm L}=20.3\,\mathrm{mm\,s^{-1}}\) was converted using the measured sensitivity \(\kappa=0.72(6)\,\mathrm{Hz^{-1}}\).
The measured in-loop Welch spectrum was corrected for the atomic response calculated from Eq.~\ref{eq:response_theory}.
For both measurement and simulation, Allan deviations were calculated from the undetrended equivalent-frequency records.
Extended Data Fig.~\ref{fig:psd_adev_comp_sim_vs_exp} compares the measured and simulated in-loop spectra and Allan deviations.

\noindent{\textit{Parameter choice and Bode analysis.}}
{For the open-loop Bode plot in Fig.~\ref{fig:nature_discriminator}d, the
\(z\)-transform of the discrete PII updates in Eqs.~\ref{eq:pii_states}
and \ref{eq:pii_output} gives
\begin{equation}
\label{eq:pii_z_transfer}
H_{\mathrm{PII}}(z)=K_{\rm P}\left[
1+\frac{\Delta t/T_{\rm I}}{1-z^{-1}}
+\frac{(\Delta t)^2/(T_{\rm I}T_{\rm II})}{(1-z^{-1})^2}
\right],
\end{equation}
\noindent where \(z=e^{i2\pi f\Delta t}\), with \(\Delta t=20\,\mathrm{ms}\)
denoting the controller update interval.
For the blue open-loop curve in Fig.~\ref{fig:nature_discriminator}d, we combined the
normalised theoretical atomic response \(G_{\mathrm{th}}(f)\) with the controller response
and the conversion factor \(\kappa/C\), using \(\kappa=0.72(6)\,\mathrm{Hz^{-1}}\) and
\(C=0.76(1)\).
Using the convention that the closed-loop sensitivity is
$1/[1+L(f)]$, we define the open-loop transfer function as
$L(f)=-(\kappa/C)G_{\mathrm{th}}(f)
H_{\mathrm{PII}}(e^{i2\pi f\Delta t})$.
Here $H_{\mathrm{PII}}$ includes the signed gain $K_{\mathrm{P}}<0$.
For the typical parameter set $K_{\mathrm{P}}=-0.5\,\mathrm{Hz}$,
$T_{\mathrm{I}}=0.24\,\mathrm{s}$ and
$T_{\mathrm{II}}=3.0\,\mathrm{s}$, the nominal open-loop gain
reaches $0\,\mathrm{dB}$ at $0.33\,\mathrm{Hz}$, where the phase
margin is $52^\circ$.
The controller was updated every $20\,\mathrm{ms}$, and its output
drove AOM~1.

\subsection{{Independent \(^{87}\mathrm{Sr}\) evaluation}}

A separate \(^{87}\mathrm{Sr}\) optical lattice {clock}\cite{Tak20}
provided an atomic reference.
{In all evaluation measurements, spin-polarised \(^{87}\mathrm{Sr}\) atoms were
interrogated on the clock \(\pi\) transitions between
{\(^{1}\mathrm S_0(m_F=\pm9/2)\) and \(^{3}\mathrm P_0(m_F=\pm9/2)\).}} Each cycle
yielded the {ground-state fraction}
{\(P^{(87)}=N_{\mathrm g}^{(87)}/(N_{\mathrm e}^{(87)}+N_{\mathrm g}^{(87)})\)},
where \(N_{\mathrm e}^{(87)}\) and \(N_{\mathrm g}^{(87)}\) are the numbers of atoms detected in {\(^{3}\mathrm P_0\) and \(^{1}\mathrm S_0\)},
respectively.

\noindent{\textit{Ramsey spectroscopy.}}
{For the Ramsey spectra in Fig.~\ref{fig:nature_ramsey}, {approximately 1000 atoms} {were prepared in the \(^{3}\mathrm P_0(m_F=+9/2)\) excited clock state and interrogated on the \(^{3}\mathrm P_0\rightarrow{}^{1}\mathrm S_0\) clock transition.} The optical lattice was operated at a depth of {\(19(2)E_{\mathrm R}\)}, for which the Raman scattering rate was estimated to be {\(8.7(10)\times10^{-3}\,\mathrm{s}^{-1}\), including the uncertainty of the lattice depth} (Ref.~\cite{Dol25}). {{The fractional collisional frequency shift at this lattice depth was below \(4\times10^{-19}\).}}}

Spectra were recorded at Ramsey dark time
\(T_{\mathrm R}=0.6\), 4, 8 and 12 s, with cavity
prestabilisation alone or with additional continuous atomic feedback.
{The AOM~2 tracking servo was disengaged} and AOM 2 advanced the probe
frequency once per experimental cycle. The displayed feedback-on
\(T_{\mathrm R}=12\)-s spectrum contained 104 sequential frequency points;
with one point per approximately 12.6-s cycle, the scan spanned approximately
1310 s. The Ramsey pulses each had duration \(\tau_{\pi/2}=17\) ms. The guide
curves use
\begin{equation}
\label{eq:ramsey_guide}
\begin{aligned}
{P^{(87)}}(\nu)&=\frac{1}{2}+\frac{C^{(87)}}{2}
\cos\!\left[2\pi(\nu-\nu_{\mathrm{res}})T_{\mathrm{eff}}\right],\\
T_{\mathrm{eff}}&=T_{\mathrm R}+\frac{4\tau_{\pi/2}}{\pi},
\end{aligned}
\end{equation}
where \(\nu_{\mathrm{res}}\) is the fitted resonance frequency and \(C^{(87)}\) is
the contrast. The finite-pulse correction
follows the rectangular-pulse Ramsey sensitivity function\cite{Fan18}.
Guides are shown for the \(T_{\mathrm R}=0.6\,\mathrm{s}\) cavity-only
spectrum and the four atomic-feedback spectra. The corresponding
\(T_{\mathrm R}=4\,\mathrm{s}\) atomic-feedback spectrum
provides the contrast {\(C^{(87)}=0.71(6)\)} used for frequency reconstruction.
The contrast obtained here was slightly lower than that reported in Ref.~\cite{Kim25}.
This may be partly due to Zeeman shifts induced by ambient magnetic-field fluctuations.
The \({}^{1}\mathrm S_0(\lvert m_F\rvert=5/2)\leftrightarrow{}^{3}\mathrm P_0(\lvert m_F\rvert=3/2)\) transition used in Ref.~\cite{Kim25} is about 22 times less sensitive to such fluctuations than the \(m_F=+9/2\) clock \(\pi\) transition used here\cite{Boyd07}.

\noindent{\textit{Open-loop frequency instability evaluation.}} Both comparison modes in {Fig.~\ref{fig:nature_stability}a} used a Ramsey dark time
\(T_{\mathrm R}=4\,\mathrm{s}\) and a cycle time
\(T_{\mathrm c}\approx4.6\,\mathrm{s}\), with approximately 0.6 s of additional time for the two
17-ms Ramsey pulses, state preparation, and detection.
For the red data, {the AOM~2 tracking servo was disengaged}. Successive cycles
probed the two inner Ramsey shoulders: the positive-slope shoulder of the
\(m_F=-9/2\) transition {(measured {ground-state}
fraction \(P_-^{(87)}\), frequency offset \(\Delta\nu_-\) below the
ZDT-stabilised \(^{88}\mathrm{Sr}\) light)}
and the negative-slope shoulder of the
\(m_F=+9/2\) transition {(\(P_+^{(87)}\), offset
\(\Delta\nu_+\) below the same light)}
(Extended Data Fig.~\ref{fig:dual_shoulder}a). Each
adjacent two-cycle pair therefore gave one comparison-frequency sample
approximately every 9.2 s.

{
We reconstruct these frequency offsets from the measured {ground-state}
fractions as
}
{\begin{equation}
\label{eq:open_loop_reconstruction}
\Delta\nu_{\pm} = \mp\frac{1}{2\pi T_{\mathrm{eff}}}
\sin^{-1}\!\left[\frac{2(P_{\pm}^{(87)}-1/2)}{C^{(87)}}\right]
+{\Delta\nu_{\mathrm{off},\pm}}.
\end{equation}}
{
Here \(\Delta\nu_{\mathrm{off},\pm}\) is the net programmed optical-frequency
offset in the evaluation branch for each shoulder: a separate fixed offset
brings the probe near the $^{87}\mathrm{Sr}$ clock transition, while AOM~2 selects the $\pm$
shoulders and fine-tunes the probe frequency.
The first term converts the measured ground-state fraction
\(P_\pm^{(87)}\) to the small residual detuning using the corresponding
Ramsey fringe.
}
The {Zeeman-averaged frequency difference} and
first-order Zeeman component were then
{\begin{equation}
\label{eq:clock_zeeman}
\begin{aligned}
\Delta\nu_{88-87}&=\frac{\Delta\nu_{+}+\Delta\nu_{-}}{2},\\
\Delta\nu_{\mathrm Z}&=\frac{\Delta\nu_{+}-\Delta\nu_{-}}{2}.
\end{aligned}
\end{equation}}
{
The half-sum \(\Delta\nu_{88-87}\) is the frequency of the
ZDT-stabilised \(^{88}\mathrm{Sr}\) light minus the Zeeman-averaged
{\(^{87}\mathrm{Sr}\) clock-transition frequency}; its mean approximates the
\(^{88}\mathrm{Sr}\)--\(^{87}\mathrm{Sr}\) isotope shift\cite{Tak17}.
The half-difference \(\Delta\nu_{\mathrm Z}\) tracks the
first-order Zeeman shift.
Because \(P_+^{(87)}\) and \(P_-^{(87)}\) were measured in successive cycles
4.6~s apart, the half-sum cancels a static first-order Zeeman shift;
magnetic-field changes between the two measurements can contribute to
\(\Delta\nu_{88-87}\).
}

Pairs were retained only when both acquisitions satisfied
\((1-C^{(87)})/2<{P_\pm^{(87)}}<(1+C^{(87)})/2\).
The acquisition record spanned approximately
\(4100\,\mathrm{s}\). Four two-cycle pairs were excluded by these criteria.
The remaining pairs were concatenated in chronological
order (Extended Data Fig.~\ref{fig:dual_shoulder}b) and treated as uniformly spaced at \(9.2\,\mathrm{s}\) for overlapping
Allan analysis.
Extended Data Fig.~\ref{fig:dual_shoulder}c shows \(\Delta\nu_{88-87}\) and \(\Delta\nu_{\mathrm Z}\) as a function of concatenated time.
Extended Data Fig.~\ref{fig:dual_shoulder}d shows the overlapping fractional Allan
deviations of the reconstructed clock-frequency difference
$\Delta\nu_{88-87}$ and first-order Zeeman component $\Delta\nu_{\mathrm{Z}}$,
calculated from the same concatenated series.

\noindent{\textit{Closed-loop frequency tracking.}} For the blue data in {Fig.~\ref{fig:nature_stability}a}, {the \(^{87}\mathrm{Sr}\) Ramsey servo
tracked} the {ZDT-stabilised light} through AOM 2.
The interrogation sequence sampled both Ramsey shoulders of each of the two
clock \(\pi\) transitions defined above.
Their four-point
combination provided a {frequency-error signal} that suppresses a
first-order Zeeman shift approximately constant over the four
interrogations.

{The four-point Ramsey error signal was formed from a rolling window spanning approximately
18.4 s; AOM 2 was updated every 4.6 s} {over a \(3300\)-s record}.
{The experimental record was continuous, with no excluded points.}
The blue Allan deviation was calculated from the successive 4.6-s corrections. Adjacent corrections share
three measurements and are therefore
correlated at short averaging times. Once tracking was established, the
AOM 2 correction recorded fluctuations in the frequency difference between
the incoming {ZDT-stabilised light} and {the Zeeman-averaged \(^{87}\mathrm{Sr}\) clock-transition frequency}.

\noindent{\textit{Dick-noise and QPN estimates.}} {The dash-dotted line in {Fig.~\ref{fig:nature_stability}a} estimates Dick aliasing of the inferred ZDT-light frequency noise by cyclic \(^{87}\mathrm{Sr}\) Ramsey sampling.} We calculated it from\cite{Santarelli98}
\begin{equation}
\label{eq:dick_noise}
\sigma_{\mathrm{Dick}}^{2}(\tau) = \frac{1}{\tau} {\sum_{k=1}^{5}} \left|\frac{g_k}{g_0}\right|^{2} \frac{S_{\nu}(k/T_{\mathrm c})}{\nu_0^{2}},
\end{equation}
where \(g_k\) are the Fourier coefficients of the finite-pulse Ramsey sensitivity function with a cycle time \(T_{\mathrm c}\approx4.6\,\mathrm{s}\), \(\nu_0\approx429~\mathrm{THz}\) is the clock-transition frequency, and \(S_\nu(f)\) is the frequency-noise power spectral density inferred from the ZDT clock's in-loop excitation-error signal, {including correction for the atomic transfer function, as shown by the red circles in Extended Data Fig.~\ref{fig:psd_adev_comp_sim_vs_exp}a.}
We truncated the sum at the fifth evaluation-cycle harmonic, \(5/T_{\mathrm c}\approx1.08\,\mathrm{Hz}\), in the roll-off region of the atomic response (Fig.~\ref{fig:nature_discriminator}d). This avoids excessive amplification of the inferred high-frequency noise by the inverse correction for the atomic transfer function near its zeros. The choice is further supported by the noise-model simulation, for which the Dick-noise estimate had already converged to within \(0.14\%\) at the fifth harmonic, compared with a sum extended to \(25~\mathrm{Hz}\) (115th harmonic).
For \(T_{\mathrm R}=4\,\mathrm{s}\) with two 17-ms Ramsey pulses, we obtain \(\sigma_{\mathrm{Dick}}(1~\mathrm{s})=5.2\times10^{-17}\).}

For the \(^{87}\mathrm{Sr}\) clock transition, {quantum projection noise {(QPN)}\cite{Itano93} was evaluated as}
\begin{equation}
\label{eq:qpn}
\sigma_{\mathrm{QPN}}^{(\mathrm{87})}(\tau) = \frac{1} {2\pi C^{(87)} T_{\mathrm{eff}}\sqrt{N^{(87)}}\,\nu_0} \left(\frac{T_{\mathrm c}}{\tau}\right)^{1/2},
\end{equation}
using the 4-s Ramsey contrast \(C^{(87)}=0.71(6)\) and atom number
\(N^{(87)}=1.0\times10^3\).
The estimated contribution was \(\sigma_{\mathrm{QPN}}^{(\mathrm{87})}(\tau)=8.7\times10^{-18}/\sqrt{\tau/\mathrm{s}}\).
For the ZDT clock with $^{88}$Sr, QPN was estimated as
\begin{equation}
\label{eq:qpnZDT}
\sigma_{\mathrm{QPN}}^{\mathrm{ZDT}}(\tau)
=
\frac{\sqrt{P_{\mathrm{set}}(1-P_{\mathrm{set}})}}
{\kappa\sqrt{R}\,\nu_0}
\frac{1}{\sqrt{\tau}},
\end{equation}
where \(P_{\mathrm{set}}\) is the excitation probability at the feedback operating point.
For the measurements at \(u_{\mathrm L}=20.3\,\mathrm{mm\,s^{-1}}\) in Fig.~\ref{fig:nature_stability}a, the values \(P_{\mathrm{set}}=0.42\), \(\kappa=0.72(6)\,\mathrm{Hz^{-1}}\) and \(R=2.8\times10^4\,\mathrm{s^{-1}}\) give \(\sigma_{\mathrm{QPN}}^{\mathrm{ZDT}}(\tau)=9.5\times10^{-18}/\sqrt{\tau/\mathrm{s}}\).
For the high-speed mode at \(u_{\mathrm L}=81.3\,\mathrm{mm\,s^{-1}}\) in Fig.~\ref{fig:nature_stability}b, the corresponding values \(P_{\mathrm{set}}=0.45\), \(\kappa=0.225(3)\,\mathrm{Hz^{-1}}\) and \(R=1.2\times10^4\,\mathrm{s^{-1}}\) give \(\sigma_{\mathrm{QPN}}^{\mathrm{ZDT}}(\tau)=4.7\times10^{-17}/\sqrt{\tau/\mathrm{s}}\).

The comparison-noise estimate shown by the black solid curve in Fig.~\ref{fig:nature_stability}a was obtained as the quadrature sum of (1) the ZDT in-loop estimate, (2) the \(^{87}\mathrm{Sr}\) Dick-noise estimate, (3) the QPN estimate of the \(^{87}\mathrm{Sr}\) evaluation transition, and (4) the ZDT QPN estimate at \(u_{\rm L}=20.3~\mathrm{mm\,s^{-1}}\). The monitored systematic-shift contribution, shown separately in purple, was not included in this quadrature sum.

\noindent{\textit{Allan deviations and confidence intervals.}
For the open-loop reconstruction, closed-loop tracking and reconstructed feedback residual, error bars
represent approximate asymmetric 68.27\% confidence intervals calculated
using the Greenhall equivalent degrees of freedom\cite{GreenhallRiley03}
and the \(\chi^2\) distribution, assuming flicker-frequency noise based on
the long-term Allan-deviation behaviour.}

\subsection{{Synthetic-noise feedback test}}

To test continuous atomic feedback for input light with {a nominal fractional Allan-deviation flicker floor of \(1\times10^{-15}\)}, we applied synthetic
flicker-frequency noise, representative of a compact reference cavity, to the
ULE-cavity-stabilised master light through AOM~1. We used the high-speed
condition \(u_{\mathrm L}=81.3~\mathrm{mm\,s^{-1}}\). At this fourfold transport velocity, the Rabi linewidth and nominal feedback capture range are expected to increase by approximately a factor of four for the same effective interaction length.
The PII controller parameters were
$|K_{\mathrm{P}}|=2\,\mathrm{Hz}$,
$T_{\mathrm{I}}=0.04\,\mathrm{s}$ and
$T_{\mathrm{II}}=1\,\mathrm{s}$.

\noindent{\textit{Noise injection.}} We generated a 400-s Gaussian fractional-frequency sequence
\(y_{\mathrm{inj},j}\), where \(j\) indexes the successive 20-ms
updates, targeting the one-sided power spectral density \(S_y(f)=h_{-1}/f\) over the represented frequency band. We chose
\(h_{-1}\) such that the
{flicker-frequency Allan-deviation floor} was
\(\sigma_{\mathrm{inj}}=[2\ln(2)h_{-1}]^{1/2}=1\times10^{-15}\).
The green dotted curve in Fig.~\ref{fig:nature_stability}b is the Allan deviation of this finite injected record, rather than the ideal infinite-record flicker floor.

\noindent{\textit{Reconstructed feedback residual.}} At each update,
AOM~1 applied the net frequency shift
\begin{equation}
\delta\nu_{\mathrm{res},j}
=\delta\nu_{\mathrm{inj},j}+\delta\nu_{\mathrm{corr},j},
\end{equation}
where \(\delta\nu_{\mathrm{inj},j}=\nu_0y_{\mathrm{inj},j}\) and \(\delta\nu_{\mathrm{corr},j}\) is the atomic-feedback correction defined
above. Thus \(\delta\nu_{\mathrm{res},j}\) gives the
residual frequency difference between the corrected light and the original
ULE-stabilised light. Its overlapping Allan deviation is shown by the green open
circles in {Fig.~\ref{fig:nature_stability}b}; the residual reaches a
\(10^{-16}\)-level floor consistent with the independently measured ULE-laser
instability.
{This reconstructed feedback residual is an in-loop diagnostic
of the net frequency shift applied through AOM~1. The estimated high-speed ZDT QPN contribution is well below the reconstructed residual and can be neglected in this test.}

\subsection{Instability of systematic frequency shifts}
At \(u_{\mathrm L}=20.3\,\mathrm{mm\,s^{-1}}\), monitored parameter fluctuations were converted to frequency shifts and analysed with fractional Allan deviations (Extended Data Fig.~\ref{fig:systematic_stability}).

\noindent\textit{Second-order Zeeman shift.}
Bias-current fluctuations gave \(\delta\nu_{\mathrm Z}=2\nu_{\mathrm Z}\delta I/I\), with \(\nu_{\mathrm Z}\approx-18\,\mathrm{Hz}\) at \(0.9\,\mathrm{mT}\).

\noindent\textit{Clock light shift.}
Fractional intensity fluctuations, monitored by a pick-off in the actively stabilised clock-light path, were multiplied by the approximately \(-1.5\,\mathrm{Hz}\) shift at \(90\,\mathrm{mW\,cm^{-2}}\).

\noindent\textit{Blackbody-radiation shift.}
Temperatures from a Pt100 sensor on the magnetic shield were converted using the expression in Ref.~\cite{Lisdat21}.

\noindent\textit{Lattice light shift.}
Comb measurements of the auxiliary-cavity-stabilised lattice laser gave a drift of about 200 kHz over 3 h near the magic frequency; frequency fluctuations were converted using approximately \(10\,\mathrm{mHz\,MHz^{-1}}\) at the operating depth. Both lattice-beam powers were stabilised to \(0.1\%\); the estimated fractional fluctuations from lattice hyperpolarisability were below \(10^{-18}\).

\noindent\textit{461-nm light shift.}
Fractional power fluctuations of the unstabilised 461-nm light were multiplied by its approximately 20-mHz shift.

\noindent
The total systematic-shift instability was calculated as the quadrature sum of these five monitored contributions, assuming that they were uncorrelated.

\subsection{Data availability}

Source and processed data underlying all main figures and Extended Data figures
will be deposited in a
public repository before publication. Reviewer access is
available through the corresponding author; the repository identifier will be
added to the final manuscript.

\subsection{Code availability}

Custom analysis and figure-generation code, the environment specification and
reproduction instructions will be deposited in a public repository before
publication. Reviewer access is available through the corresponding author;
the repository identifier and software licence will be added to the final
manuscript.
}

\end{methods}

\begingroup
\setlength{\parskip}{4pt}
\noindent
\textbf{Use of AI tools.}
Generative AI tools were used to assist with manuscript drafting and
editing and with the development and review of analysis code.
The authors reviewed and revised the text, independently checked the
code and verified its outputs against the source data, and take full
responsibility for the work.\par
\noindent\textbf{Funding.} This work was supported by the Japan Science and
Technology Agency (JST) MIRAI Programme (grant number JPMJMI18A1).\par
\noindent\textbf{Author contributions.} R.T., S.O., S.T., K.N. and H.K.
developed the experimental setup. R.T. and K.N. collected and analysed the
experimental data. M.T. and I.U. operated the \(^{87}\mathrm{Sr}\) optical
lattice clock. H.K. conceived and supervised the project. All authors discussed the
experimental results and reviewed the manuscript.\par
\noindent\textbf{Competing interests.} The authors declare no competing
interests.\par
\noindent\textbf{Correspondence.} H.K.
(\texttt{katori@amo.t.u-tokyo.ac.jp}).
\endgroup

\clearpage
\begin{extendeddatafigure}[!t]
\centering
\includegraphics[width=0.94\textwidth,pagebox=cropbox,clip]{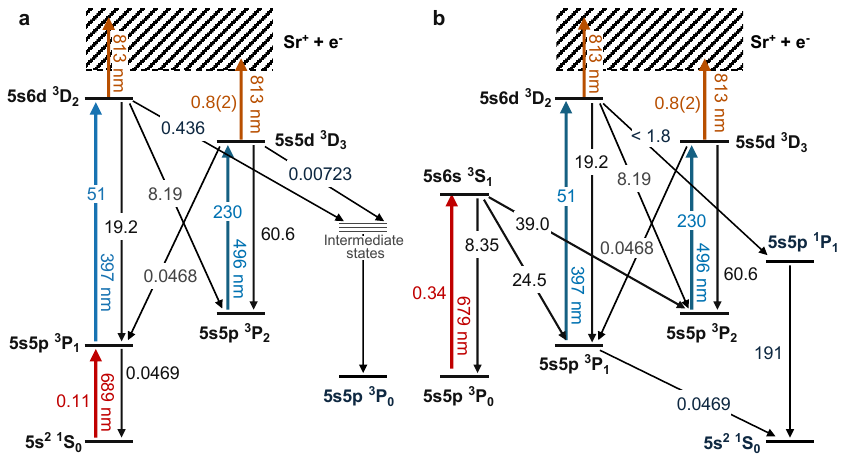}
\caption{
\textbf{Rate-equation model of cross-talk in the state-selective ionisation readout.}
\textbf{a,} Pathways transferring population from \(^{1}\mathrm S_0\)
to \(^{3}\mathrm P_0\) during ground-state readout.
\textbf{b,} Pathways transferring population from \(^{3}\mathrm P_0\)
to \(^{1}\mathrm S_0\) during excited-state readout.
{
Upward red arrows show excitation by the 689- and 679-nm selector lasers;
upward blue arrows show excitation by the 397- and 496-nm ionisation-pump
lasers; upward orange arrows show photoionisation by the 813-nm lattice
light.
Numerical labels associated with the red and blue arrows give the
angular Rabi frequencies $\Omega$; those associated with downward
black arrows give radiative relaxation rates.
Both are in units of $10^6\,\mathrm{s}^{-1}$.
The orange label $0.8(2)$ gives the lattice-induced photoionisation
rate $\Gamma_{\mathrm{ion}}$ in the same units, measured at
$U=600E_{\mathrm{R}}$ for atoms populated in the
$5s5d\,{}^3D_3$ state.
The values $8.19$ and $0.0468$ denote combined direct and cascade
contributions and cascade-mediated transfer, respectively.
The upper-limit label $<1.8$ on the ${}^3D_2\rightarrow{}^1P_1$
branch indicates incomplete atomic-rate information.
For this transition, we used $0.9(5)\times10^6\,\mathrm{s}^{-1}$,
assuming a uniform distribution between zero and the upper limit.
The model uses excitation rates inferred from the Rabi frequencies
and detunings and gives the steady-state cross-talk fractions
$\bar{\eta}_{\mathrm{ge}}=5.6(4)\%$ and
$\bar{\eta}_{\mathrm{eg}}=4(2)\%$ under continuous selector
illumination.
These fractions are conditional estimates for the nominal rate set
(Methods).
Only selected pathways are shown.
}
}
\label{fig:crosstalk}
\end{extendeddatafigure}

\begin{extendeddatafigure}[!t]
\centering
\includegraphics[width=0.92\textwidth]{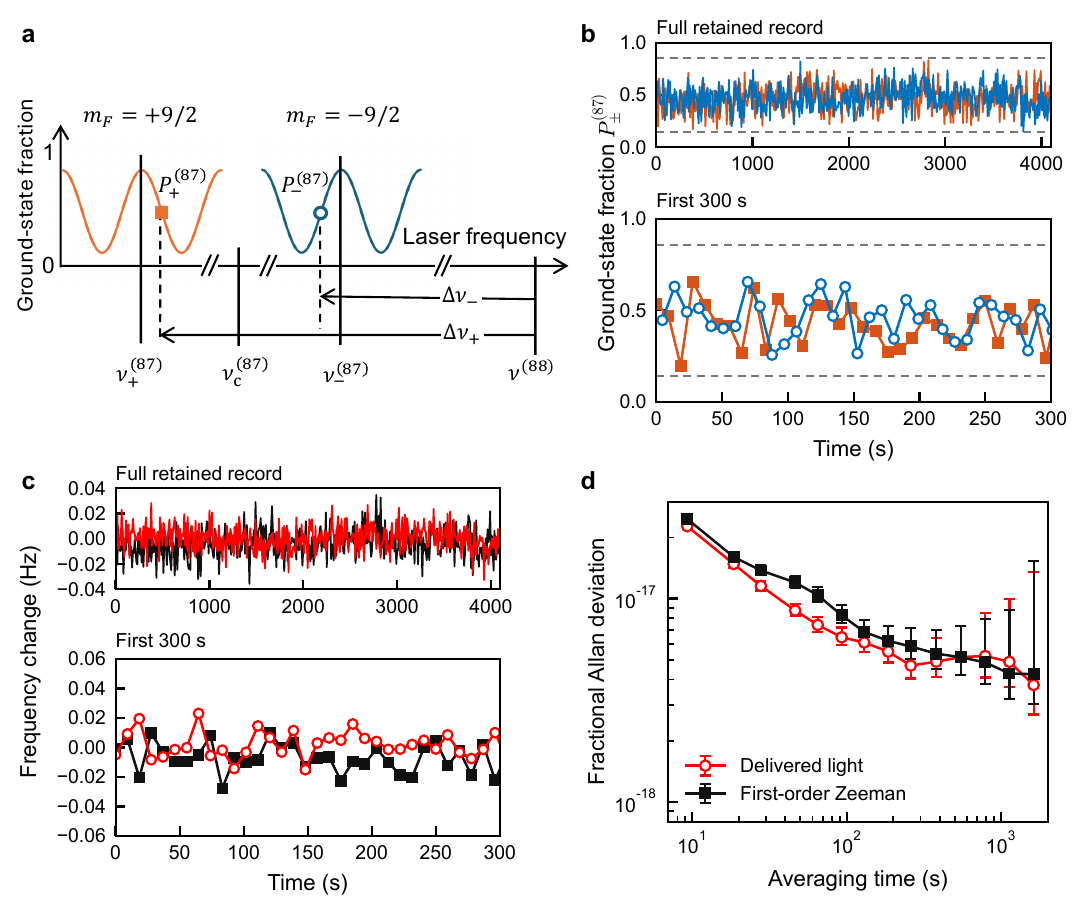}
\caption{{
\textbf{Open-loop evaluation of ZDT-light and first-order Zeeman fluctuations.}
{\textbf{a,} The \(^{88}\mathrm{Sr}\) ZDT-stabilised
light probes the inner Ramsey shoulders of the \(m_F=\pm9/2\) clock
transitions in the separate \(^{87}\mathrm{Sr}\) reference.
{\(P_\pm^{(87)}\) are the ground-state fractions, and \(\Delta\nu_\pm\) denote
the ZDT-stabilised light frequency minus the corresponding Ramsey-shoulder
frequency, giving offsets of about \(62\,\mathrm{MHz}\).}
The central \(\nu_{\rm c}^{(87)}\) marks the Zeeman-averaged clock frequency.
A fixed frequency offset brings the probe near resonance; AOM~2 selects and
fine-tunes the shoulders. The residual detuning is reconstructed from
\(P_\pm^{(87)}\) (Methods).}
\textbf{b,} {Ground-state fractions} \(P_-^{(87)}\) (blue open circles) and
\(P_+^{(87)}\) (orange squares) with {the AOM~2 tracking servo disengaged} and
\(T_{\mathrm R}=4\,\mathrm{s}\). Grey {dashed} lines at
{\(P^{(87)}=(1\pm C^{(87)})/2\)} mark the {valid range} of this frequency
conversion (\(C^{(87)}=0.71(6)\)).
\textbf{c,} Reconstruction gives
\(\Delta\nu_{88-87}=(\Delta\nu_++\Delta\nu_-)/2\) (red), the
ZDT-stabilised \(^{88}\mathrm{Sr}\) light frequency minus the
Zeeman-averaged {\(^{87}\mathrm{Sr}\) clock-transition frequency} (about the
\(^{88}\mathrm{Sr}\)--\(^{87}\mathrm{Sr}\) isotope shift), and
\(\Delta\nu_{\mathrm Z}=(\Delta\nu_+-\Delta\nu_-)/2\) (black),
which tracks the first-order Zeeman shift. The traces show changes from
their means.
Upper plots show the full retained series; lower plots show its first 300 s. In b and c, retained time advances by 9.2 s per retained two-cycle pair, with the four excluded pairs and their intervals omitted.
\textbf{d,} Overlapping fractional Allan deviations of the two
reconstructed components{, from the same concatenated
series.
}
}}
\label{fig:dual_shoulder}
\end{extendeddatafigure}

\begin{extendeddatafigure}[!t]
\centering
\includegraphics[width=0.98\textwidth]{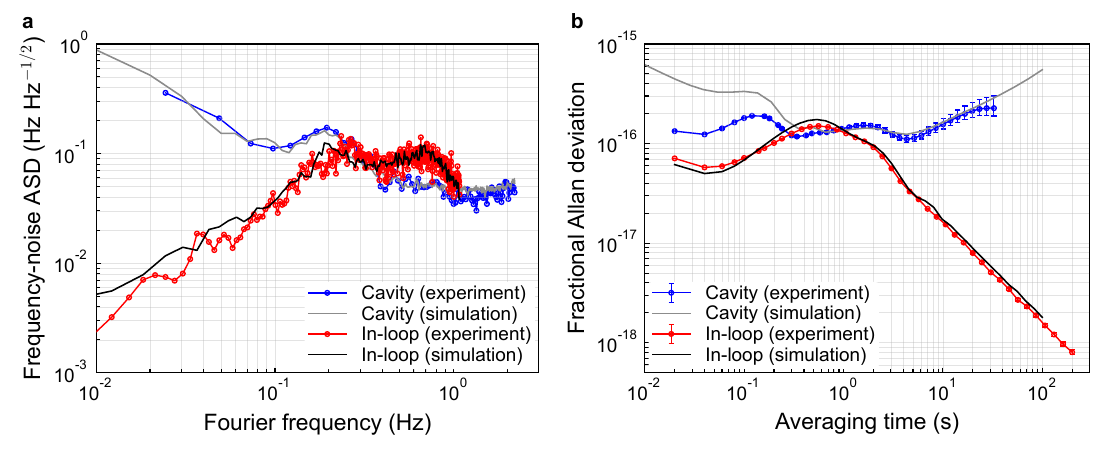}
\caption{\textbf{Measured and simulated ZDT-feedback diagnostics.}
\textbf{a,} Amplitude spectral density (ASD) of the atomic-feedback signal
channel expressed as equivalent frequency noise, in units of
\(\mathrm{Hz\,Hz^{-1/2}}\).
\textbf{b,} Fractional overlapping Allan deviations of the corresponding four
measured and simulated series.
{In both panels, blue open circles denote
cavity-prestabilised light measurements, and red open circles denote
ZDT-feedback in-loop measurements. Grey and black solid curves show the
corresponding cavity-prestabilised and in-loop simulations, respectively.} The
experimental feedback-off and feedback-engaged
records were acquired at transport velocities
{\(u_{\mathrm L}=40.6\,\mathrm{mm\,s^{-1}}\)} and
\(20.3\,\mathrm{mm\,s^{-1}}\), respectively.
}
\label{fig:psd_adev_comp_sim_vs_exp}

\end{extendeddatafigure}

\begin{extendeddatafigure}[!t]
\centering
\includegraphics[width=0.98\textwidth]{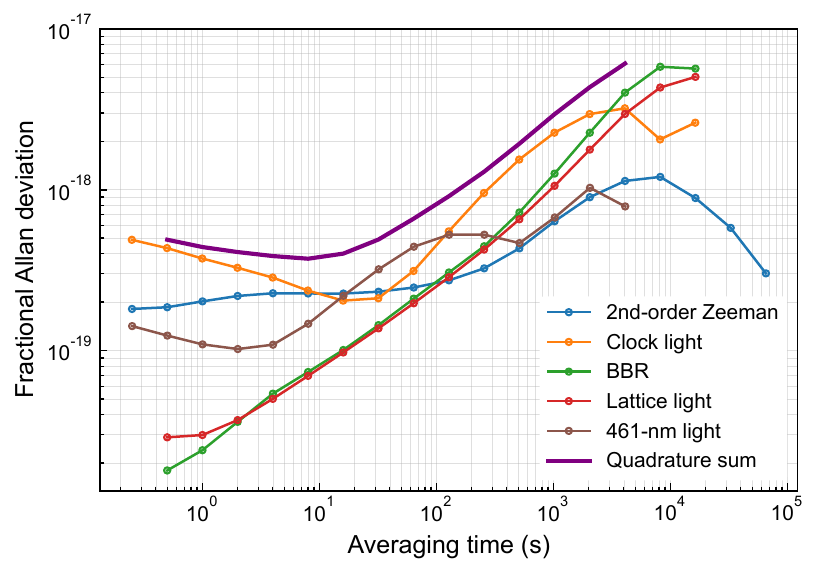}
\caption{{\textbf{Estimated instability from fluctuations in systematic frequency shifts.}}
{
Blue, orange, green, red, and brown curves show contributions from the second-order Zeeman shift, clock light shift, blackbody-radiation (BBR) shift, lattice light shift, and 461-nm light shift, respectively. The purple curve shows the quadrature sum of the individual Allan deviations, assuming that the underlying frequency-shift fluctuations are uncorrelated. The conversion from monitored experimental parameters to frequency shifts is described in Methods.
}}
\label{fig:systematic_stability}
\end{extendeddatafigure}

\end{document}